\documentclass[
 pra,
 amsmath,amssymb,
 aps, superscriptaddress,
]{revtex4-2}

\usepackage{graphicx}
\usepackage{dcolumn}
\usepackage{bm}
\usepackage{hyperref}
\usepackage{setspace}
\usepackage{xcolor}
\usepackage{soul}

\begin{document}

\title{
Competition of short- and long-range interactions in 
\texorpdfstring{$O(n)$}{O(n)} Nagle-Kardar models}

\author{Alessandro Campa}
\email{alessandro.campa@iss.it}
\affiliation{Department of Neuroscience, Istituto Superiore di Sanit\`{a}, Viale Regina Elena 299, 00161 Roma, Italy} 
\affiliation{INFN, Sezione di Roma1, 00185 Roma, Italy}

\author{Vahan Hovhannisyan}
\email{v.hovhannisyan@yerphi.am}
\affiliation{A. I. Alikhanyan National Science Laboratory, 2 Alikhanyan Brothers Street, 0036
Yerevan, Armenia} 

\author{Stefano Ruffo}
\email{ruffo@sissa.it}
\affiliation{Istituto dei Sistemi Complessi (ISC), Consiglio Nazionale delle Ricerche (CNR),
Via Madonna del Piano 10, 50019 Sesto Fiorentino, Italy}
\affiliation{INFN, Sezione di Firenze, 50019 Sesto Fiorentino, Italy}
\affiliation{SISSA, Via Bonomea 265, 34136 Trieste, Italy}

\author{Nikita Titov}
\email{nikita.titov@units.it}
\affiliation{Department of Physics, University of Trieste, Strada Costiera 11, 34151 Trieste, Italy}

\author{Andrea Trombettoni}
\email{atrombettoni@units.it}
\affiliation{Department of Physics, University of Trieste, Strada Costiera 11, 34151 Trieste, Italy}
\affiliation{INFN, Sezione di Trieste, 34136 Trieste, Italy}

\date{\today}

\begin{abstract}
We study a one-dimensional chain of $O(n)$ spins with competing antiferromagnetic nearest-neighbour and ferromagnetic all-to-all interactions. This model is the $O(n)$ generalization of the Nagle-Kardar model, initially formulated for Ising spins  \cite{nagle1970ising,kardar1983crossover} and then extended to planar rotators \cite{campa2006dynamics}. Using a Hubbard--Stratonovich transformation, we study the phase diagram. We show that in the canonical ensemble the structure of the phase diagram 
found for the Ising ($n=1$) and XY ($n=2$) 
Nagle-Kardar models 
persists at any finite, integer $n$. Denoting with $K$ and $J$ the nearest-neighbour and the all-to-all couplings respectively, and considering $J$ positive, there is a second-order line in the $(K,T)$ plane, terminating in a tricritical point $(K_*,T_*)$, at which a first-order line starting from $(K/J=-1/2, T/J=0)$ also ends. We show that the first-order transition survives at finite temperatures for every finite $n$, although the transition becomes purely continuous in the spherical limit $n\to\infty$. For several values of $n$, we numerically confirm the location of the tricritical point. We also show that 
along the first-order line the jump in magnetization $\Delta m$ vanishes as $(T_*-T)^{1/2}$ when approaching the tricritical point. Finally, we develop a $1/n$ expansion to investigate how the first-order region disappears in the spherical limit. An exact cancellation up to the cubic order in temperature gives rise to a remarkably slow decay of the local tricritical temperature, $T_* \sim (n)^{-1/4}$.
\end{abstract}

\maketitle

\tableofcontents

\section{Introduction}

Competing interactions acting on different length scales are a recurring source of complex behaviour in condensed matter and statistical physics.
Spin systems offer a simple setting in which to study this competition, since ferromagnetic couplings favor alignment and antiferromagnetic ones favor anti-alignment.
Even interactions extending over only a few lattice spacings can give rise to frustration, as in the $J_1$--$J_2$ model with ferromagnetic nearest-neighbour (NN) and antiferromagnetic next-nearest-neighbour interactions~\cite{redner1981one,diep2004frustrated,campa2019ising}.
When the ferromagnetic interaction is short-ranged and the antiferromagnetic one extends over much larger distances, the competition can stabilize modulated structures such as stripes and bubbles~\cite{seul1995domain,giuliani2009,chakrabarty2011modulation}.

The competition between short- and long-range interactions is especially interesting because of the 
peculiar thermodynamic properties of long-range systems.
We call an interaction long-range when its pair potential decays at large distances as $1/r^{\alpha}$ with $\alpha \le d$, $d$ being the spatial dimension.
Examples include gravitational and unscreened Coulomb systems, dipolar magnets, wave--particle interactions in plasmas and free-electron lasers, and, more recently, atoms coupled to optical cavities and trapped ions~\cite{dauxois2002dynamics,campa2009statistical,campa2014physics,defenu2023long}.
For all-to-all interactions, the Kac prescription makes the energy extensive while the system remains nonadditive \cite{campa2014physics}. In the absence of additivity, the microcanonical entropy can develop convex regions, and the microcanonical and canonical ensembles can predict different equilibrium states~\cite{hertel1971soluble,barre2001inequivalence,bouchet2005classification,campa2009statistical}.
Well known consequences include negative microcanonical specific heat~\cite{lynden1968gravo}, temperature jumps at microcanonical transitions and distinct canonical and microcanonical tricritical points~\cite{barre2001inequivalence,mukamel2005breaking,campa2019ising}.

Whether these effects arise depends on the nature of the interactions.
In the Curie--Weiss model, for instance, the ferromagnetic mean-field coupling gives rise to a continuous transition and the two ensembles agree.
Adding a competing short-range interaction can change the order of the transition and lead to ensemble inequivalence~\cite{mukamel2005breaking,campa2014physics,campa2026restoration}.
Of particular interest in this context is the question of what determines the occurrence and the extent of the first-order region.

A particularly simple example is the Nagle--Kardar model~\cite{nagle1970ising,bonner1971,kardar1983crossover}, an Ising chain with a ferromagnetic mean-field coupling $J>0$ and an NN coupling $K$.
In one dimension, the NN interaction alone cannot sustain long-range order at $T>0$, whereas sufficiently slowly decaying interactions can give rise to a magnetic transition~\cite{dyson1969existence,thouless1969long}.
The mean-field term allows for such a transition while keeping the model exactly solvable through a Hubbard--Stratonovich transformation followed by a transfer-matrix calculation \cite{kardar1983crossover}.
For $K<0$ the two couplings compete, and the ground state switches from ferromagnetic to antiferromagnetic at $K/J=-1/2$.
As the strength of the antiferromagnetic coupling $K$ increases, the canonical transition changes from continuous to first-order at the tricritical point $(K/J, T/J) = (-\tfrac{1}{2}\ln 3/\sqrt{3},\,1/\sqrt{3}) \approx (-0.317,\,0.577)$~\cite{kardar1983crossover,mukamel2005breaking}. It was shown that in the microcanonical ensemble the continuous line extends beyond the canonical tricritical point down to a distinct microcanonical tricritical point, below which the transition is accompanied by a temperature jump~\cite{mukamel2005breaking}.

Owing to its simplicity, the Nagle--Kardar model has become very useful for studying how short-range couplings modify the thermodynamics of long-range systems, and it has been generalized in several directions. Several extensions of the Nagle--Kardar model have been considered, including its study in two dimensions \cite{kardar1983crossover,kardar1983phase,kardar1983helix} and with Potts variables \cite{kaufman1984pseudodimensional,campa2026potts}.
Replacing Ising spins with planar rotators gives a model with a qualitatively similar canonical phase diagram, again with distinct canonical and microcanonical tricritical points~\cite{campa2006dynamics}.
Adding a competing next-nearest-neighbour coupling to the Ising chain superimposes local frustration on the competition between short- and long-range interactions and produces an unexpectedly rich canonical phase diagram, with eight qualitatively different structures featuring tricritical points, triple points, critical points, critical end points and re-entrant behaviour~\cite{campa2019ising}.
The effect of anisotropy has also been studied for planar rotators~\cite{dauxois2010models}.
Recently, a study of the Nagle--Kardar model in a transverse field showed that quantum fluctuations shrink the first-order region and restore ensemble equivalence above a threshold field of order $J/2$~\cite{campa2026restoration}. Models with short-range interactions in the presence of mean-field terms have also been studied for spin-$1$ systems and for other short-range terms~\cite{dauxois2010models,hovhannisyan2017}.

In both the Ising and XY versions of the Nagle--Kardar model, the first-order line extends down to the ground-state crossing at $K/J=-1/2$ and $T=0$. A natural question is how the first-order transition depends on the number $n$ of spin components.
For Ising spins ($n=1$) the ferromagnetic and antiferromagnetic ground states are the only ones available at $K/J=-1/2$, and the system can pass from one to the other only discontinuously.
For vector spins ($n \ge 2$), on the other hand, the degeneracy at $K/J=-1/2$ extends to a continuous family of canted states that interpolate between the two, allowing the magnetization to vary continuously from zero to saturation at no energy cost \cite{campa2006dynamics}.

In the spherical limit $n\to\infty$~\cite{berlin1952spherical,stanley1968spherical}, the model can be solved in closed form, as we discuss in the following.
We will show that the transition remains continuous at every positive temperature, with the transition line ending at $(K/J,T/J)=(-1/2,0)$ without a tricritical point.
Given that the first-order transition is present for $n=1$ and $n=2$ and absent for $n=\infty$, one may ask whether it disappears at some critical number of components $n_c$, or whether it survives for every finite $n$.
In the latter case, one can ask how rapidly the first-order region shrinks as the spherical limit is approached.

In this paper, we study these questions by considering the $O(n)$ Nagle--Kardar chain in the canonical ensemble, with spin length normalized as $|\mathbf{S}_i|^2=n$ so that the transition temperature at $K=0$ is $T=J$ for all $n$.
Using an $n$-component Hubbard--Stratonovich transformation, we reduce the problem to the calculation of the free energy of an NN $O(n)$ chain in a uniform field.
The largest eigenvalue of the zero-field transfer operator of this chain is known exactly~\cite{stanley1969exact}.
We derive closed expressions for the zero-field susceptibility and for the quartic Landau coefficient $a_4$ along the instability line, and show that for every finite $n$ the latter becomes negative at sufficiently strong antiferromagnetic coupling.
A first-order region therefore survives at positive temperature for every finite $n$, and there is no threshold $n_c$. We locate the tricritical point for several values of $n$ and find no numerical evidence that a competing minimum at finite magnetization preempts it.
From the analysis of results at various values of $n$, we show that the magnetization jump $\Delta m$ along the first-order line vanishes as $(T_*-T)^{1/2}$ on approaching the tricritical temperature $T_*$.
Finally, a $1/n$ expansion around the spherical limit reveals a remarkably slow decay of the tricritical temperature, $T_*/J\approx(4n)^{-1/4}$.
In the leading $1/n$ contribution to $T^2a_4$, all terms up to the cubic order in temperature cancel exactly.
Therefore, sizable deviations from the spherical behaviour persist even for a large number of spin components.

The paper is organized as follows.
In Sec.~\ref{sec:model} we introduce the model and its solution through the Hubbard--Stratonovich transformation.
In Sec.~\ref{sec:first_order} we show that a first-order transition survives for every finite $n$.
In Sec.~\ref{sec:termination} we determine the tricritical point and the behaviour of the magnetization jump $\Delta m$ along the first-order line.
In Sec.~\ref{sec:large_n} we discuss the spherical limit and the large-$n$ expansion.
Section~\ref{sec:conclusions} contains our conclusions, while more technical details are in the Appendices.

\section{The Model}
\label{sec:model}

We consider a one-dimensional lattice with an $n$-component classical vector $\mathbf{S}_i$ at each site $i$ of length $|\mathbf{S}_i| = \sqrt{n}$. The spins interact both through a nearest-neighbour coupling and a ferromagnetic mean-field coupling with coupling constants $K$ and $J$, respectively. The Hamiltonian is then given by
\begin{equation}
  H = -\frac{J}{2N}\left|\sum_{i=1}^N \mathbf{S}_i\right|^2
      - \frac{K}{2}\sum_{i=1}^N \mathbf{S}_i \cdot \mathbf{S}_{i+1}.
  \label{eq:hamiltonian}
\end{equation}
In the following we set $J = 1$, measuring energies and temperatures in units of $J$. Our choice of normalization 
\begin{equation}|\mathbf{S}_i| = \sqrt{n}
\label{norm}
\end{equation}
fixes the zero-field variance of a single spin component to $\langle S_{i,1}^2 \rangle = 1$ for every $n$. This choice is routinely made in the discussion of the large-$n$ limit of $O(n)$ models~\cite{stanley1968spherical,stanley1969exact,titov2026from,titov2026on}. We observe that the 
choice~\eqref{norm} is compatible with the fact that the end points of the transition line in the $(K,T)$-plane are the same for all $n$, as we show in the following.

For antiferromagnetic NN coupling there is a competition between the two interaction terms. By introducing the average magnetization $\mathbf{m} = N^{-1}\sum_{i=1}^N \mathbf{S}_i$ the energy per spin can be written as
\begin{equation}
  \frac{H}{N} = \frac{nK}{2}
  - \left(\frac{1}{2} + K\right)|\mathbf{m}|^2
  - \frac{K}{N}\sum_{i=1}^N \left|\frac{\mathbf{S}_i + \mathbf{S}_{i+1}}{2} - \mathbf{m}\right|^2.
  \label{eq:ground_state}
\end{equation}
As the last term is nonnegative for $K<0$ and vanishing both for aligned spins ($|\mathbf{m}| = \sqrt{n}$) and alternating spins ($|\mathbf{m}| = 0$), one finds that the ground state changes from ferromagnetic for $-1/2 < K < 0$ to antiferromagnetic for $K < -1/2$. Exactly at the boundary $K=-1/2$ the second term vanishes and any configuration where $(\mathbf{S}_i + \mathbf{S}_{i+1})/2 = \mathbf{m}$ is an exact ground state. While for Ising spins the only possibility is $|m|=0, 1$, vector spins can cant through any relative angle $\theta$ between two spins such that $|\mathbf{m}| = \sqrt{n}\cos(\theta/2)$. At the ground-state crossing, this allows the system to interpolate continuously between the ferromagnetic and antiferromagnetic configurations without any energy cost.

Throughout this paper we remain in the canonical ensemble and write the partition function at inverse temperature $\beta = 1/T$ ($k_B = 1$) as
\begin{equation}
  Z_N = \int \left(\prod_{i=1}^N \mathrm{d}\Omega_i\right) e^{-\beta H},
  \label{eq:partition_function}
\end{equation}
where $\mathrm{d}\Omega_i$ is the normalized  measure on the sphere $|\mathbf{S}_i| = \sqrt{n}$. 

Next, we decouple the mean-field interaction via an $n$-dimensional Hubbard--Stratonovich transformation with auxiliary vector $\mathbf{x} \in \mathbb{R}^n$:
\begin{equation}
  Z_N = \left(\frac{\beta N}{2\pi}\right)^{n/2}
        \int_{\mathbb{R}^n} \mathrm{d}^n x \,
        e^{-\frac{\beta N}{2}|\mathbf{x}|^2}\, Z_{\mathrm{sr},N}(\beta, K, |\mathbf{x}|).
  \label{eq:hs_partition}
\end{equation}
Because of the $O(n)$ invariance, the remaining spin integral depends only on the magnitude $x = |\mathbf{x}|$ and by aligning the first coordinate axis along $\mathbf{x}$ one can write the partition function of this model as a purely NN $O(n)$ chain in a uniform field $x$:
\begin{equation}
  Z_{\mathrm{sr},N}(\beta, K, x)
  = \int \left(\prod_{i=1}^N \mathrm{d}\Omega_i\right)
    \exp\!\left(\frac{\beta K}{2}\sum_{i=1}^N \mathbf{S}_i \cdot \mathbf{S}_{i+1}
    + \beta x \sum_{i=1}^N S_{i,1}\right).
  \label{eq:Z_sr}
\end{equation}

Defining the free energy per spin of this short-range chain,
\begin{equation}
  f_{\mathrm{sr}}(\beta, K, x)
  = -\lim_{N \to \infty} \frac{1}{\beta N}\ln Z_{\mathrm{sr},N}(\beta, K, x),
  \label{eq:f_sr}
\end{equation}
we evaluate~\eqref{eq:hs_partition} by the saddle-point method in the thermodynamic limit $N \to \infty$ at fixed $n$, giving the canonical free energy per spin
\begin{equation}
  f = -\lim_{N \to \infty} \frac{1}{\beta N}\ln Z_N = \min_{x \ge 0} \tilde{f}(x),
  \qquad \tilde{f}(x) = \frac{1}{2}x^2 + f_{\mathrm{sr}}(\beta, K, x).
  \label{eq:free_energy}
\end{equation}
Differentiating $\tilde{f}(x)$ with respect to $x$ yields the stationarity condition
\begin{equation}
  x = -\frac{\partial f_{\mathrm{sr}}(\beta, K, x)}{\partial x}
    = \lim_{N \to \infty} \frac{1}{N}\left\langle \sum_{i=1}^N S_{i,1} \right\rangle_{\!\mathrm{sr}}
    \equiv m_{\mathrm{sr}}(\beta, K, x),
  \label{eq:stationarity}
\end{equation}
where $m_{\mathrm{sr}}(\beta, K, x)$ is the equilibrium magnetization per spin of the short-range chain in a uniform field $x$. 

At the minimum of $\tilde{f}(x)$ the variable $x$ equals the uniform magnetization $m = |\mathbf{m}|$ of the original model. This magnetization satisfies the self-consistent equation of state
\begin{equation}
  m = m_{\mathrm{sr}}(\beta, K, m).
  \label{eq:eos}
\end{equation}
As the model is symmetric under spin inversion, the free energy of the short-range model is even in $x$ and, thus, the paramagnetic state with $m=0$ is always a solution of \eqref{eq:eos}. Canonical equilibrium is selected by the global minimum of $\tilde{f}(x)$ in~\eqref{eq:free_energy}.

With our spin normalization $|\mathbf{S}_i| = \sqrt{n}$, the canonical phase diagram in the $(K, T)$ plane shares the same endpoints across $n$: the transition lines for Ising ($n = 1$), XY ($n = 2$), and the spherical limit ($n \to \infty$) all descend from $(K, T) = (0, 1)$ and meet at the zero-temperature ground-state crossing $(-1/2, 0)$. For $n = 1$ and $n = 2$ the transition switches from continuous to first-order below a tricritical point, shifting from $(K_{\mathrm{tc}}, T_{\mathrm{tc}}) \approx (-0.317,\, 0.577)$ at $n = 1$ to $(-0.335,\, 0.546)$ at $n = 2$ \cite{nagle1970ising}. In the following sections, we discuss what happens at intermediate $n$ and how the spherical limit is approached at large $n$.

\section{Presence of a First-Order Transition for Every Finite \texorpdfstring{$n$}{n}}
\label{sec:first_order}

To determine the order of the transition from the paramagnetic phase, we expand the variational free energy $\tilde{f}(x) = \frac{1}{2}x^2 + f_{\mathrm{sr}}(\beta, K, x)$ in even powers of $x$:
\begin{equation}
  \tilde{f}(x) = \tilde{f}(0) + \frac{1}{2}(1 - \chi_{\mathrm{sr}})\,x^2
                 + \frac{a_4}{24}\,x^4 + O(x^6),
  \label{eq:landau}
\end{equation}
where $\chi_{\mathrm{sr}} = -\partial^2 
f_{\mathrm{sr}}/ \partial x^2|_{x=0}$ is the zero-field susceptibility of the short-range chain and $a_4 = \partial^4 
f_{\mathrm{sr}} / \partial x^4|_{x=0}$ governs its nonlinear field response. At $\chi_{\mathrm{sr}} = 1$ the paramagnetic minimum loses local stability and the sign of $a_4$ determines the order of the transition: For $a_4 > 0$ it can be locally continuous, while for $a_4 < 0$ the transition is first-order. Moreover, if $a_4 < 0$ at $\chi_{\mathrm{sr}} = 1$,
then $\tilde{f}(x) < \tilde{f}(0)$ for any sufficiently
small non-vanishing $x$.
Since the bounded spin length implies
$\tilde{f}(x)\to+\infty$ as $x\to\infty$, the global
minimum has therefore to occur at a nonzero magnetization. This shows that the global minimum on the instability line has to lie at a finite magnetization $m$, whereas at sufficiently high temperature $m=0$ is the global minimum.  The two phases must therefore cross above the instability line with a discontinuous jump in the magnetization.

To determine the coefficients $\chi_{\mathrm{sr}}$ and $a_4$ we first define the transfer operator of the short-range chain. The free energy is then given by $f_{\mathrm{sr}} = -T\ln\lambda_{\max}$, where $\lambda_{\max}$ is the largest eigenvalue of the  transfer kernel
\begin{equation}
  \mathcal{T}(\mathbf{S}, \mathbf{S}')
  = \exp\!\left(\frac{k}{n}\,\mathbf{S}\cdot\mathbf{S}' + \frac{x}{2T}(S_1 + S_1')\right),
  \qquad k \equiv \frac{nK}{2T}.
  \label{eq:transfer_kernel}
\end{equation}

At zero field this operator is $O(n)$-invariant, and for the Funk-Hecke theorem its eigenfunctions are given by the $n$-dimensional spherical harmonics \cite{Atkinson2012}.
All eigenfunctions of a given degree $\ell$ share the same eigenvalue (thus all eigenvalues except the one corresponding to $\ell =0$ are degenerate), and they can be most easily computed
using the zonal spherical harmonic of degree $\ell$ (see on this point Appendix~\ref{app:perturbation}). For our specific operator the eigenvalues at zero field are expressed in terms of modified Bessel functions \cite{cucchieri1997continuum}:
\begin{equation}
  \lambda_\ell(k)
  = \Gamma\!\left(\frac{n}{2}\right)\left(\frac{|k|}{2}\right)^{1 - n/2}
    \operatorname{sgn}(k)^\ell\, I_{n/2 - 1 + \ell}(|k|),
  \qquad \ell = 0, 1, 2, \dots.
  \label{eq:bessel_eigs}
\end{equation}
In the following, we use the leading eigenvalue $\lambda_0$ and the two subsequent ones $\lambda_1, \lambda_2$. We define the normalized eigenvalues:
\begin{equation}
  u \equiv \frac{\lambda_1(k)}{\lambda_0(k)}, \qquad
  v \equiv \frac{\lambda_2(k)}{\lambda_0(k)} = 1 - \frac{nu}{k},
  \label{eq:uv_bessel}
\end{equation}
where the identity $v = 1 - nu/k$ follows directly from a standard Bessel recurrence. The eigenvalues in Eq. (\ref{eq:bessel_eigs}) are actually those of the operator
(\ref{eq:transfer_kernel}) at zero field normalized by the surface of the $n-1$-sphere of radius $\sqrt{n}$; however, this normalization is irrelevant since we need only the normalized
eigenvalues $u$ and $v$.

The zero-field susceptibility $\chi_{\mathrm{sr}}$ can be written in terms of these eigenvalues alone as 
(see Appendix~\ref{app:perturbation}):
\begin{equation}
    \chi_{\mathrm{sr}} = T^{-1}(1 + u)/(1 - u). 
\end{equation}   
Since $u = u(k)$ depends only on $k$, setting $\chi_{\mathrm{sr}} = 1$ yields the paramagnetic instability line in parametric form $(K(k), T(k))$:
\begin{equation}
  T(k) = \frac{1 + u(k)}{1 - u(k)}, \qquad
  K(k) = \frac{2k}{n}\,\frac{1 + u(k)}{1 - u(k)}.
  \label{eq:instability}
\end{equation}
Along this instability line, as discussed in 
Appendix~\ref{app:perturbation} the fourth-order Landau coefficient takes the form 
\begin{equation}
  T^2 a_4 = 3T^2 - 1
            - \frac{2(n - 1)}{n + 2}\left(3T\,\frac{1 + v}{1 - v} - 2\right).
  \label{eq:a4}
\end{equation}
The second term is only present for vector spins $n\geq2$, which allow $S_{i,1}^2$ to fluctuate and, therefore, couple the field response to the $\ell=2$ eigenvalue of the transfer matrix. By formally setting $n=1$ in the previous expression one recovers the known Ising results $T^2 a_4 = 3T^2 - 1$, which changes sign at $T_* = 1/\sqrt{3}$~\cite{nagle1970ising,kardar1983crossover}. We remark that the parametric expressions (\ref{eq:instability}) define the instability line for equilibrium states for the values of $k$ for which the fourth-order Landau
coefficient is positive. On the other hand, if the fourth-order Landau coefficient is negative, the expressions define a spinodal transition line between metastable states.

To answer the question whether a first-order region survives at every finite $n > 1$, we take the antiferromagnetic limit $k \to -\infty$. Substituting the large-argument Bessel expansion
\begin{equation}
  I_\nu(|k|) \sim \frac{e^{|k|}}{\sqrt{2\pi|k|}}
  \left(1 - \frac{4\nu^2 - 1}{8|k|} + O(|k|^{-2})\right)
  \label{eq:bessel_asymp}
\end{equation}
into~\eqref{eq:bessel_eigs}--\eqref{eq:uv_bessel} gives
\begin{equation}
  u \sim -1 + \frac{n - 1}{2|k|}, \qquad
  T \sim \frac{n - 1}{4|k|}, \qquad
  1 - v  \sim \frac{n}{|k|}.
  \label{eq:strong_af_uv}
\end{equation}
Substituting this limit and $T \to 0$ into~\eqref{eq:a4} yields
\begin{equation}
  \lim_{k \to -\infty} T^2 a_4
  = -\frac{3}{n(n + 2)} < 0.
  \label{eq:strong_af}
\end{equation} 
Because $a_4$ is negative for sufficiently strong antiferromagnetic coupling at every finite integer $n$, a finite temperature first-order region exists for every finite $n$, despite continuous zero-temperature canting. At the same time, the limit $-3/[n(n + 2)]$ vanishes as $n \to \infty$, which is a precursor of the fully continuous transition line in the spherical model, which we discuss in the last section.

\section{Tricritical Point and Magnetization Jump}
\label{sec:termination}

Along the antiferromagnetic instability line, $a_4$ changes sign from $a_4 = 6/(n + 2) > 0$ at $K = 0$ to negative as $k \to -\infty$. A local tricritical candidate $(K_*, T_*)$ can be obtained by the conditions:
\begin{equation}
  \chi_{\mathrm{sr}}(K_*, T_*) = 1, \qquad
  a_4(K_*, T_*) = 0, \qquad
  a_6(K_*, T_*) > 0 \qquad (K_* < 0),
  \label{eq:tc_cond}
\end{equation}
where $a_6 \equiv \partial^6 
f_{\mathrm{sr}}/\partial x^6|_{x=0}$ ensures the stability of the free energy at $x = 0$. For Heisenberg spins the eigenvalues simplify to $$u = \coth k - 1/k; \quad  v = 1 - 3u/k,$$ yielding the tricritical point $(K_*, T_*) \approx (-0.3496,\, 0.5213)$.

The conditions~\eqref{eq:tc_cond} do not guarantee that a different minimum at finite magnetization cannot have already lower free energy at the tricritical candidate point. In canonical equilibrium, $(K_*, T_*)$ is the true tricritical point if and only if $\tilde{f}(x) > \tilde{f}(0)$ for every $x > 0$ at $(K_*, T_*)$. Introducing the dimensionless field $h \equiv x/T_*$ and evaluating $\lambda_{\max}(h)$ at $(K_*, T_*)$ yields
\begin{equation}
  \ln\frac{\lambda_{\max}(h)}{\lambda_{\max}(0)} < \frac{T_*}{2}\,h^2
  \qquad \text{for every } h > 0.
  \label{eq:non_preemption}
\end{equation}
Since $|S_{i,1}| \le \sqrt{n}$ implies $\ln[\lambda_{\max}(h)/\lambda_{\max}(0)] \le \sqrt{n}\,h$, Eq.~\eqref{eq:non_preemption} holds automatically for $h > 2\sqrt{n}/T_*$, restricting the check to a finite interval.

The exact result for Ising spins guarantees that the local candidate is the true canonical tricritical point \cite{nagle1970ising,kardar1983crossover,campa2019ising}. We checked~\eqref{eq:non_preemption} numerically for $n = 2, 3, 10, 50$ by reducing the transfer operator to a one-dimensional integral equation and discretizing with Gauss--Jacobi quadrature (see Appendix~B). This check confirms, at least numerically for these values of $n$, that the conditions \eqref{eq:tc_cond} define the coordinates of the tricritical point. To show analytically that there does not exist a competing minimum at finite magnetization remains, therefore, an open problem.

\begin{figure}
    \centering
    \includegraphics[width=0.7\linewidth]{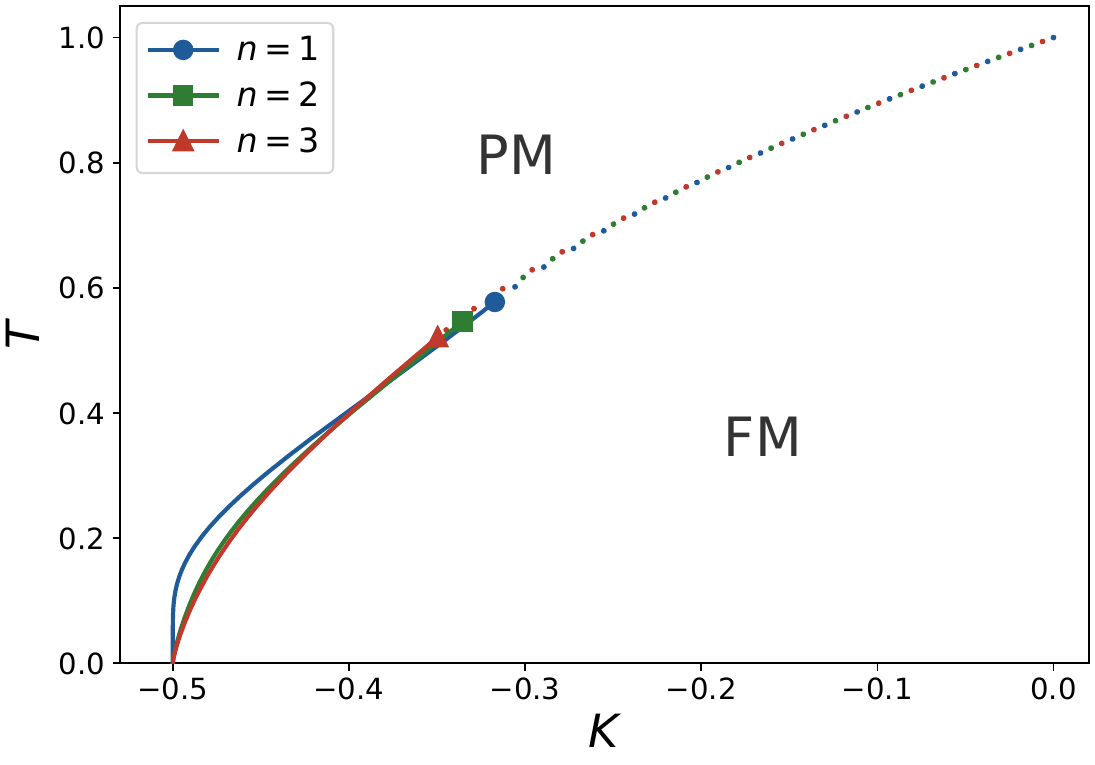}
    \caption{Canonical phase diagram of the $O(n)$ Nagle--Kardar chain for Ising ($n=1$), XY ($n=2$), and Heisenberg ($n=3$) spins, in units of $J=1$. The dotted and solid lines denote continuous and first-order transitions, respectively, between the paramagnetic (PM) and ferromagnetic (FM) phases. All three phase boundaries connect the mean-field critical point $(K,T)=(0,1)$ to the zero-temperature ground-state crossing $(K,T)=(-1/2,0)$, while the location of the tricritical point (filled symbols) depends on $n$. }
    \label{fig:phase_diagramm}
\end{figure}

To further verify that the first-order transition line terminates
at $(K_*,T_*)$, we study how the discontinuity in the
magnetization vanishes as we approach this point along the
coexistence line. We denote the magnitude of this discontinuity
by $\Delta m$. Assuming ~\eqref{eq:non_preemption} holds, the equilibrium magnetization jump $\Delta m$ closes smoothly as $(K, T) \to (K_*, T_*)$. Exactly at the coexistence point, both {\it i)} degeneracy $\tilde{f}(\Delta m) = \tilde{f}(0)$; and {\it ii)} stationarity $\tilde{f}'(\Delta m) = 0$ hold. We extend the Landau expansion to sixth order:
\begin{equation}
  \tilde{f}(x) = \tilde{f}(0) + \frac{1}{2}(1 - \chi_{\mathrm{sr}})\,x^2
                 + \frac{a_4}{24}\,x^4 + \frac{a_6}{720}\,x^6 + O(x^8).
\end{equation}
Dividing the two conditions {\it i)} and {\it ii)} by $\Delta m^2$ and $\Delta m$, respectively, gives
\begin{equation}
  \frac{1}{2}(1 - \chi_{\mathrm{sr}}) + \frac{a_4}{24}\,\Delta m^2 + \frac{a_6}{720}\,\Delta m^4 = 0, \qquad
  (1 - \chi_{\mathrm{sr}}) + \frac{a_4}{6}\,\Delta m^2 + \frac{a_6}{120}\,\Delta m^4 = 0
  \label{eq:coex_pair}
\end{equation}
to the leading order. Subtracting twice the first equation from the second eliminates $1 - \chi_{\mathrm{sr}}$ and yields
\begin{equation}
  \Delta m^2 = -15\,\frac{a_4}{a_6} + O(a_4^2), \qquad
  1 - \chi_{\mathrm{sr}} = \frac{5}{8}\,\frac{a_4^2}{a_6} + O(a_4^3).
  \label{eq:jump_asymptotics}
\end{equation}
The second relation in~\eqref{eq:jump_asymptotics} shows that $1 - \chi_{\mathrm{sr}} = O(a_4^2)$, so the coexistence curve meets the instability line $\chi_{\mathrm{sr}} = 1$ tangentially at $(K_*, T_*)$. Because $a_4$ crosses zero linearly with temperature along the instability line, it follows the same linear behaviour $-a_4 \propto T_* - T$ along coexistence, and the first relation in~\eqref{eq:jump_asymptotics} immediately yields the square-root closure \cite{ellis2008asymptotic}
\begin{equation}
  \Delta m \propto (T_* - T)^{1/2}.
  \label{eq:sqrt_closure}
\end{equation}
We emphasize that the exponent $1/2$ characterizes the
vanishing of the magnetization discontinuity along the
first-order transition line and is distinct from the usual
tricritical exponent $\beta_{\mathrm{tc}}=1/4$, which describes
the onset of spontaneous magnetization upon lowering the
temperature at fixed $K=K_*$.

\begin{figure}[t]
  \centering
  \includegraphics[width=0.72\linewidth]{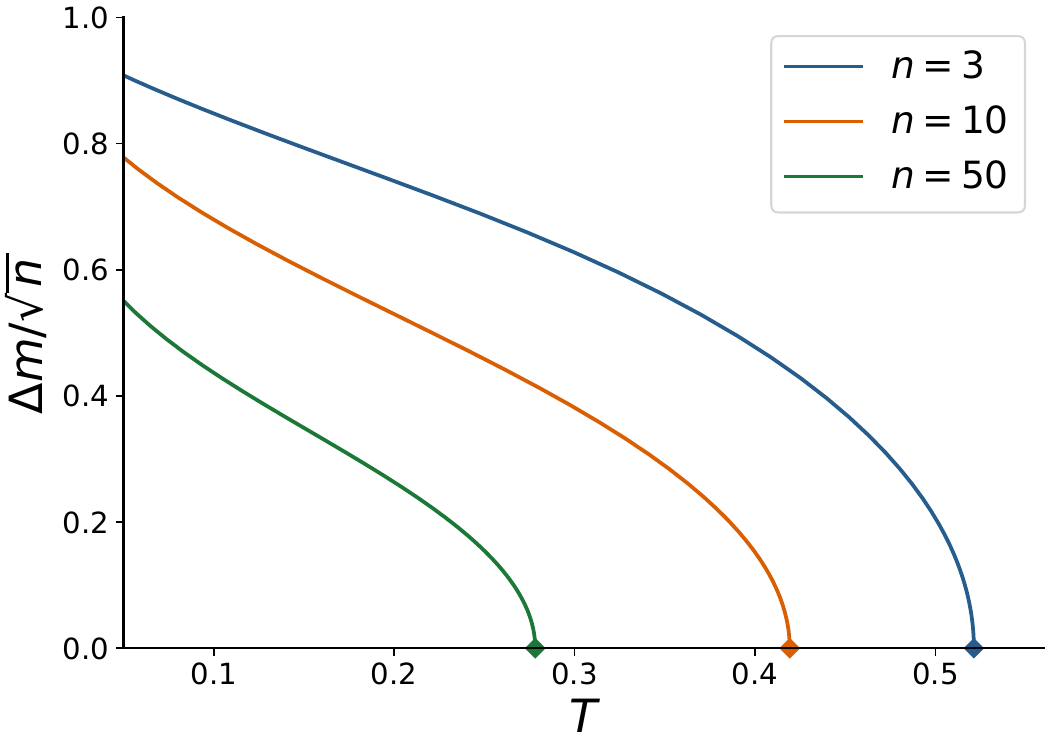}
  \caption{Termination of the equilibrium magnetization jump $\Delta m/\sqrt{n}$ versus temperature $T$ for $n = 3, 10, 50$, obtained by minimizing $\tilde{f}(x)$ via the one-dimensional transfer kernel of Appendix~B.}
  \label{fig:jump_closure}
\end{figure}

In Figure~\ref{fig:jump_closure} we plot the magnetization jump as a function of temperature for different $n$, showing that as $n$ increases, the jump becomes smaller. The jump disappears at $T^*$, which decreases for larger $n$.

The closing of the magnetization jump also determines how the latent heat per spin $L$ vanishes. Using
the stationarity of the free energy, we obtain
\begin{equation}
L=T(s_{\mathrm{PM}}-s_{\mathrm{FM}})
=T\frac{\partial}{\partial T}\left(\tilde{f}(x)-\tilde{f}(0)\right)\vert_{x=\Delta m}=-\frac{T}{2}\frac{\partial \chi_{\mathrm{sr}}}{\partial T}
\Delta m^2+O(\Delta m^4),
\end{equation}
where $s_{\mathrm{PM}}$ and $s_{\mathrm{FM}}$ are the entropies per spin evaluated on the first-order transition line in the paramagnetic and ferromagnetic phase respectively, and the temperature derivative is taken at fixed $K$. Since $-\partial\chi_{\mathrm{sr}}/\partial T$ remains finite and positive at the
tricritical point, it follows that
$L\propto \Delta m^2\propto T^*-T$.

\section{Large-$n$ Limit}
\label{sec:large_n}

In this section, we perform the spherical limit and calculate the leading order correction in $1/n$ to the location of the tricritical point which allows us to determine its scaling behaviour with respect to $n$.

In the limit $n \to \infty$, the classical $O(n)$ model approaches the spherical model~\cite{berlin1952spherical,stanley1968spherical}. In our case this spherical model has competing short- and long-range interactions. The spherical constraint, enforced through a Lagrange multiplier $\mu$, replaces the local spin constraints 
$|\mathbf{S}_j|^2 = n$~\cite{mattis1985the}. The spherical constraint is enforced on average by adding the term $\frac{\mu}{2}\sum_{j=1}^N (|\mathbf{S}_j|^2 - n)$ to the Hamiltonian and setting the derivative of the free energy with respect to $\mu$ to zero. By passing to Fourier modes $\mathbf{S}_q = N^{-1/2}\sum_{j=1}^N e^{-iqj}\mathbf{S}_j$, the Hamiltonian can be written as
\begin{equation}
  H_\mu = -\frac{\mu n N}{2}
          + \frac{1}{2}(\mu - 1 - K)\,|\mathbf{S}_0|^2
          + \frac{1}{2}\sum_{q \neq 0}(\mu - K\cos q)\,|\mathbf{S}_q|^2.
\end{equation}
Next, we single out the uniform condensate $\mathbf{S}_0 = \sqrt{N}\,\mathbf{m}$ and integrate all other modes. This gives the saddle point equations $\partial_\mu f = 0$ as $N \to \infty$:
\begin{equation}
  (\mu - 1 - K)m = 0, \qquad
  1 = \frac{m^2}{n} + T\int_{-\pi}^{\pi} \frac{\mathrm{d}q}{2\pi}\,\frac{1}{\mu - K\cos q}
    = \frac{m^2}{n} + \frac{T}{\sqrt{\mu^2 - K^2}}.
  \label{eq:spherical_constraint}
\end{equation}
In the regime $K > -1/2$, the uniform mode $1 + K$ lies above the band edge $-K$, but as one decreases the temperature from the paramagnetic phase, $\mu$ becomes equal to $1 + K$ at $T_c = \sqrt{(1 + K)^2 - K^2}$. As is standard in the spherical model, the Lagrange multiplier is then pinned to its critical value below $T_c$. This gives a continuous transition along
\begin{equation}
  T_c = \sqrt{1 + 2K}, \qquad
  \frac{m^2}{n} = 1 - \frac{T}{T_c} \quad (T \le T_c).
  \label{eq:spherical_tc}
\end{equation}
On the other hand, if $K < -1/2$ then $|K| > 1 + K$ and the integral on the right hand side of Eq.~\eqref{eq:spherical_constraint} diverges before the Lagrange multiplier can reach $1 + K$. This leads to $m=0$ for all finite temperatures. The spherical critical line, therefore, terminates at $(K, T) = (-1/2, 0)$, where the uniform eigenvalue $1 + K$ meets the staggered band edge $-K$.

Next, we determine how the tricritical candidate $(K_*, T_*)$ approaches this endpoint of the spherical limit. To this end, we expand the quartic Landau coefficient along the antiferromagnetic instability line in powers of $1/n$ as a function of $T \in (0, 1)$,
\begin{equation}
  T^2 a_4 = 3T^2 - 1
            - \frac{2(n - 1)}{n + 2}\left(3T\,\frac{1 + v}{1 - v} - 2\right),
  \label{eq:a4_recall}
\end{equation}
Eliminating the $\ell = 2$ eigenvalue $v$ via the Bessel ratios used previously (as shown in Appendix~\ref{app:large_n_a4}) yields at fixed temperature
\begin{equation}
  T^2 a_4 = \frac{12T^4}{n(1 + T^2)}+\frac{b(T)}{n^2} + O(n^{-3}).
  \label{eq:a4_large_n}
\end{equation}

Equation~\eqref{eq:a4_large_n} shows that, at any fixed positive temperature $T$, the quartic Landau coefficient is positive for sufficiently large $n$.
Remarkably, however, all terms through cubic order in $T$ cancel, leaving a purely quartic leading term that vanishes rapidly as $T \to 0$.

Because the large-$n$ expansions used in Appendix~\ref{app:large_n_a4} remain uniform down to $T=0$ one can determine $b(0)$ directly from the exact strong-antiferromagnetic limit $\lim_{T\to0}T^2a_4=-3/[n(n+2)]$. This results in two competing terms in the expression at leading order
\begin{equation}
  T^2 a_4 \simeq \frac{12T^4}{n} - \frac{3}{n^2}.
  \label{eq:balance}
\end{equation}
Enforcing the condition for the tricritical point $a_4 = 0$ gives $T_* \sim (4n)^{-1/4}$, while the corresponding coupling can be determined by writing $K = 2Tu/(1 - v)$ and expanding $u, v$ to leading order in $1/n$. Finally the large-$n$ scaling of the tricritical point is then given by
\begin{equation}
  T_* \sim (4n)^{-1/4}, \qquad
  K_* + \frac{1}{2} \sim \frac{1}{4\sqrt{n}}.
  \label{eq:scaling_law}
\end{equation}

\begin{figure}[t]
  \centering
  \includegraphics[width=0.8\linewidth]{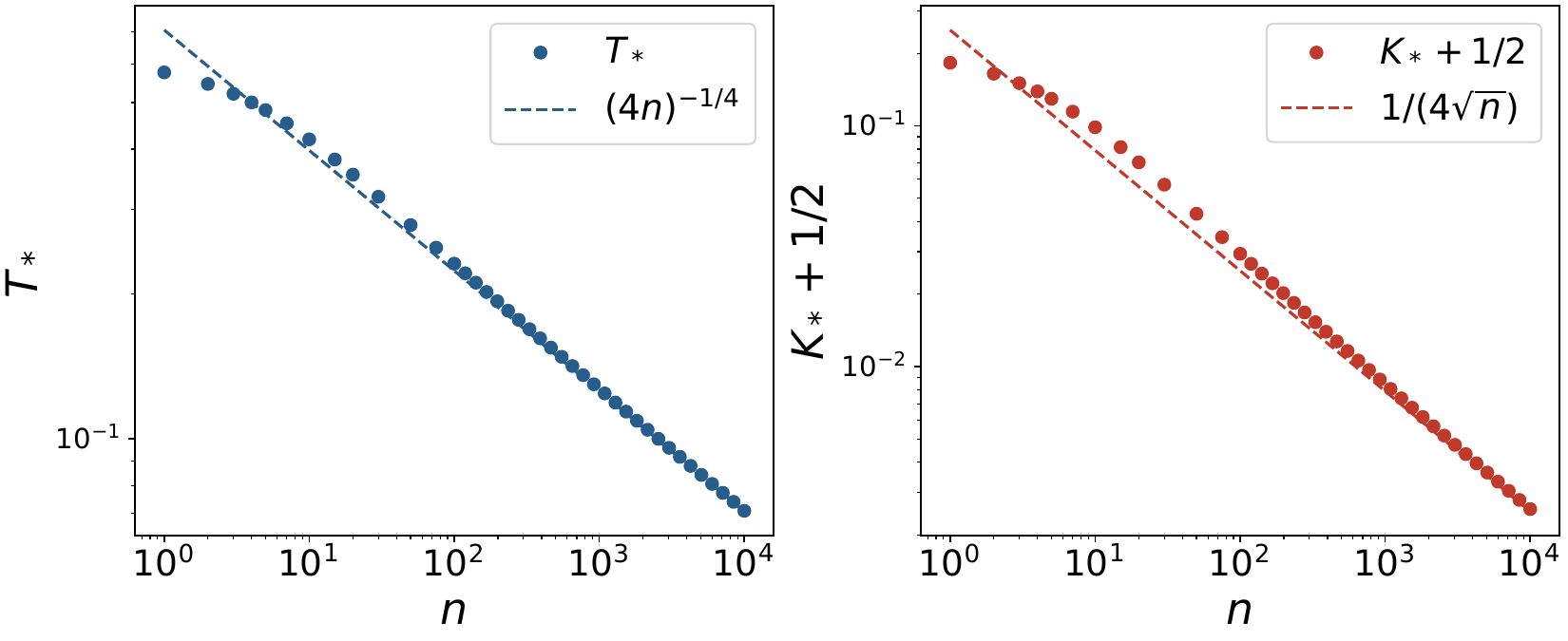}
  \caption{Large-$n$ scaling of the tricritical candidate $(K_*, T_*)$ from $n = 1$ to $n = 10^4$: (Left) temperature $T_*$ against $(4n)^{-1/4}$, and (Right) coupling shift $K_* + 1/2$ against $1/(4\sqrt{n})$ from~\eqref{eq:scaling_law}.}
  \label{fig:large_n_scaling}
\end{figure}

In Figure~\ref{fig:large_n_scaling} we compare the scaling behaviour derived here with the numerical solutions, showing a good agreement at large $n$. This scaling law is established analytically for the tricritical candidate; whether it also describes the true equilibrium tricritical point at arbitrarily large finite $n$ rests on ruling out a competing minimum at finite magnetization for general $n$.

\section{Conclusions}
\label{sec:conclusions}
In this paper, we showed that the first-order transition in a one-dimensional chain of $O(n)$ spins with competing antiferromagnetic nearest-neighbour and ferromagnetic all-to-all interactions persists at any finite $n$, which might be not immediately intuitive since for $n>1$ the spins can cant, which allows them to continuously interpolate between the ferromagnetic and antiferromagnetic ground state at $K=-1/2$. Nevertheless, this is not enough to eliminate the finite temperature first-order transition. Therefore, there is no threshold value $n_c$ beyond which this transition becomes purely continuous. We determined the location of this tricritical point, provided that no competing minima preempts it, which we verified numerically for several values of $n$. Finally, the expansion around the spherical limit revealed a surprisingly slow decay of the local tricritical temperature, $T_*\sim(4n)^{-1/4}$, originating from an exact cancellation of terms through cubic order in temperature. Consequently, even for a relatively large value such as $n=50$, the tricritical temperature remains as high as $T_*\approx0.278$. This illustrates how substantial deviations from the spherical limit can persist even for systems with a large number of spin components. 

It would be of theoretical interest to confirm that our tricritical candidate is the true tricritical point at any $n$, which comes down to analytically verifying the inequality \eqref{eq:non_preemption}. Notice that, in the case one would find a competing minimum with smaller free energy, then the second-order line would end at a critical end-point where it would meet the first-order line. The first-order line in turn would finish at a critical point, and that would mean that it would separate -- between the critical endpoint and the critical point -- two different equilibrium states with different finite magnetizations.

In this respect, the following remarks can be made. As we have emphasized, we have found no numerical evidence of a competing minimum preempting the computed tricritical point,
that we found for any finite value of $n$.
However, in the hypothesis that this competing minimum exists, it would imply {\it a fortiori} the existence of a first order transition.
But there is also a further hint, before computing the location of the tricritical point, on the presence, for any $n$, of a first order transition. In fact, if we take the parametric
expressions (\ref{eq:instability}) for $|k| \to \infty$ 
(where $k =\frac{nK}{2T}$), we obtain as asymptotic values $T=0$ and $K=-(n-1)/(2n)$. Thus, at any finite $n$ the equilibrium instability line cannot
tend, asymptotically, to the point $(K,T)=(-1/2,0)$, where we know that there is a first order transition. Unless this phase transition is present only at zero temperature, this implies the presence
of a line of first order transition departing from the point $(K,T)=(-1/2,0)$.

Another avenue of future research can be the inclusion of different short-range interaction terms e.g. next-nearest-neighbour interactions studied in \cite{campa2019ising} for the Ising case. In particular, it would be interesting to investigate whether the \(n^{-1/4}\) scaling persists upon introducing additional short-range interactions. Another interesting extension of our work is to perform the calculation in the microcanonical ensemble and investigate how the region of ensemble inequivalence evolves with increasing spin dimensionality and ultimately approaches the spherical limit.

\begin{acknowledgments}
    We gratefully thank N. Defenu and G. Gori for many discussions and common work on the topics presented here. N.T. and A.T. acknowledge funding from the European Union’s Horizon Europe Research and Innovation Programme under the Marie Sk\l{}odowska-Curie Doctoral Network MAWI (Matter-Wave Interferometers) under the grant agreement No. 101073088.   
\end{acknowledgments}

\appendix
\section{Derivation of \texorpdfstring{$\chi_{\mathrm{sr}}$}{chi\_sr} and \texorpdfstring{$a_4$}{a\_4}}
\label{app:perturbation}
In this appendix, we derive the coefficients $\chi_{\mathrm{sr}}$ and $a_4$ of the Landau expansion \eqref{eq:landau} using the eigenfunctions of the transfer matrix $T_0$. First, we set $h \equiv x/T$ and denote by $T_0$ the zero-field transfer operator normalized by its leading eigenvalue $\lambda_0(k)$. The expansion of the leading eigenvalue of $e^{h S_1/2} T_0 e^{h S_1/2}$ for small $h$ reads:
\begin{equation}
  L(h) \equiv \frac{\lambda_{\max}(h; k)}{\lambda_0(k)} = 1 + L_2 h^2 + L_4 h^4 + O(h^6).
  \label{eq:app_L_exp}
\end{equation}
By performing a similarity transformation with
$U=e^{-hS_1/2}$, we obtain the simpler operator
$$
U \left(e^{hS_1/2}\mathcal{T}_0 e^{hS_1/2}\right) U^{-1}
=\mathcal{T}_0 e^{hS_1},
$$
which has the same eigenvalues as the original operator.
Its right eigenvalue equation reads
\begin{equation}
  T_0 e^{h S_1}\psi = L(h)\,\psi.
  \label{eq:app_eig}
\end{equation}
All $O(n - 1)$ rotations fixing $\hat{\mathbf{e}}_1$ leave $S_1$ invariant and thus the dominant eigenfunction of $T_0 e^{hS_1}$ in the expansion mixes only the zonal spherical harmonics (denoting by zonal spherical harmonic a spherical harmonic that is invariant under all rotations leaving a given axis fixed and thus depends only on the polar angle with respect to that axis). The zonal spherical harmonic of degree \(\ell\) is a polynomial in \(S_1\) and an eigenfunction of \(T_0\) with eigenvalue \(\lambda_\ell(k)/\lambda_0(k)\). In this basis the zero-field transfer matrix is given by $T_0 = \operatorname{diag}(1, u, v, \dots)$. Since $\langle S_1 \rangle = 0$, $\langle S_1^2 \rangle = 1$, and $\langle S_1^4 \rangle = 3n/(n + 2)$ on $|\mathbf{S}| = \sqrt{n}$, the first three basis states are
\begin{equation}
  |0\rangle = 1, \qquad
  |1\rangle = S_1, \qquad
  |2\rangle = \frac{S_1^2 - 1}{\sqrt{A_n}}, \qquad
  A_n \equiv \langle (S_1^2 - 1)^2 \rangle = \langle S_1^4 \rangle - 1 = \frac{2(n - 1)}{n + 2}.
  \label{eq:app_basis}
\end{equation}
From~\eqref{eq:app_basis} one can infer how multiplication by $S_1$ acts on $|0\rangle$ and $|1\rangle$:
\begin{equation}
  S_1|0\rangle = |1\rangle, \qquad
  S_1|1\rangle = S_1^2 = |0\rangle + \sqrt{A_n}\,|2\rangle,
  \label{eq:app_S1_action}
\end{equation}
which immediately yields the norm $\|S_1^2|0\rangle\|^2 = \|S_1|1\rangle\|^2 = 1 + A_n$ and hence the higher-power matrix elements
\begin{equation}
  \langle 0|S_1^4|0\rangle = \langle 0|S_1^3|1\rangle = \langle 1|S_1^3|0\rangle = \langle 1|S_1^2|1\rangle = 1 + A_n.
  \label{eq:app_moments}
\end{equation}
By fixing the normalization $\langle 0|\psi\rangle = 1$, one can expand the eigenfunction $\psi$ as
\begin{equation}
  \psi = |0\rangle + h\,c_1|1\rangle + h^2\,c_2|2\rangle + h^3\bigl(c_3|1\rangle + c_{3,3}|3\rangle\bigr) + O(h^4).
  \label{eq:app_psi}
\end{equation}
Next we match terms at each order in $h$ between the left- and right-hand sides of \eqref{eq:app_eig}, which at first order in $h$ yields
\begin{equation}
   c_1 = \frac{u}{1 - u}.
  \label{eq:app_a1}
\end{equation}
At second-order in $h$ one can determine both $L_2$ and $c_2$
\begin{equation}
  L_2 = \frac{1}{2} + c_1 = \frac{1 + u}{2(1 - u)}, \qquad
   c_2 = \frac{v\sqrt{A_n}}{1 - v}\,L_2.
  \label{eq:app_L2_a2}
\end{equation}
Because $f_{\mathrm{sr}}(x) - f_{\mathrm{sr}}(0) = -T\ln L(x/T) = -(L_2/T)x^2 + O(x^4)$, this gives the zero-field susceptibility
\begin{equation}
  \chi_{\mathrm{sr}} =\frac{1}{T}\,\frac{1 + u}{1 - u}.
\end{equation}
For the fourth-order calculation, it is convenient to introduce $t \equiv (1 + u)/(1 - u)$, so that
\begin{equation}
  L_2 = \frac{t}{2}, \qquad
  c_1 = \frac{t - 1}{2}, \qquad
  \frac{1}{1 - u} = \frac{t + 1}{2}, \qquad
  c_2 = \frac{v\sqrt{A_n}}{1 - v}\,\frac{t}{2}.
  \label{eq:app_t_subs}
\end{equation}

At third order in $h$ matching the relevant terms gives
\begin{equation}
  c_3 = c_1\!\left[\frac{1 + A_n}{6}(1 + 3c_1) + \sqrt{A_n}\,c_2\right] - \frac{L_2 c_1}{1 - u},
  \label{eq:app_a3}
\end{equation}
while at fourth order in $h$ one obtains
\begin{align}
  L_4 &= \frac{A_n t^2 v}{4(1 - v)}
         + \frac{1 + A_n}{24}(3t^2 - 2t)
         - \frac{t(t^2 - 1)}{8}.
  \label{eq:app_L4}
\end{align}

Finally, expanding $f_{\mathrm{sr}}(x) - f_{\mathrm{sr}}(0) = -(L_2/T)x^2 - T^{-3}(L_4 - \frac{1}{2}L_2^2)x^4 + O(x^6)$ and comparing with the quartic term $\frac{a_4}{24}x^4$ of the Landau expansion gives
\begin{align}
  T^3 a_4 &= t\!\left[3t^2 - 1 - A_n\!\left(3t\,\frac{1 + v}{1 - v} - 2\right)\right].
\end{align}
On the instability line $\chi_{\mathrm{sr}} = 1$, the previous expression simplifies to
\begin{equation}
  T^2 a_4 = 3T^2 - 1 - \frac{2(n - 1)}{n + 2}\left(3T\,\frac{1 + v}{1 - v} - 2\right).
\end{equation}

\section{One-Dimensional Finite-Field Transfer Kernel}
\label{app:1d_kernel}

Because the dominant eigenfunction depends only on the normalized projection $s_1$ along the field direction, one can decompose the spin as $\mathbf{S}/\sqrt{n} = (s_1, \sqrt{1 - s_1^2}\,\mathbf{e})$, where $\mathbf{e} \in S^{n-2}$ is a transverse unit vector. The product in transfer matrix reads in this decomposition
\begin{equation}
  \frac{\mathbf{S}\cdot\mathbf{S}'}{n}
  = s_1 s_1' + \sqrt{(1 - s_1^2)(1 - s_1'^2)}\,\mathbf{e}\cdot\mathbf{e}'.
\end{equation}
This allows one to integrate out $\mathbf{e}'$, which gives the zero-field eigenvalue in $n-1$ dimensions, which we denote by $\lambda_0^{(n-1)}(a)$. In this way, one can reduce the $n$-dimensional eigenvalue problem to a single, one-dimensional integral equation:
\begin{equation}
  \lambda\,\psi(s_1) = \int_{-1}^1 \rho_n(s_1')\,\mathcal{K}_h(s_1, s_1')\,\psi(s_1')\,\mathrm{d}s_1',
  \label{eq:app_1d_eig}
\end{equation}
with marginal density $\rho_n(s_1)$ on $S^{n-1}$ and reduced kernel $\mathcal{K}_h$:
\begin{align}
  \rho_n(s_1) &= \frac{\Gamma(n/2)}{\sqrt{\pi}\,\Gamma\bigl((n - 1)/2\bigr)}\,(1 - s_1^2)^{(n-3)/2}, \\
  \mathcal{K}_h(s_1, s_1') &= \exp\!\left(k s_1 s_1' + \frac{h\sqrt{n}}{2}(s_1 + s_1')\right)
  \lambda_0^{(n-1)}\!\left(k\sqrt{(1 - s_1^2)(1 - s_1'^2)}\right).
\end{align}

To evaluate the largest eigenvalue numerically, we discretize
Eq.~\eqref{eq:app_1d_eig} using Gauss--Jacobi quadrature with
nodes and weights $(s_i,\omega_i)$ corresponding to the measure
$\rho_n(s)\,\mathrm{d}s$. The resulting eigenvalue problem can
be written in terms of the symmetric matrix
\begin{equation}
  M_{ij}(h) = \sqrt{\omega_i\omega_j}\,
  \mathcal{K}_h(s_i,s_j),
\end{equation}
whose largest eigenvalue approximates $\lambda_{\max}(h;k)$. For the global stability check at $(K_*, T_*)$ in Section~\ref{sec:termination}, we evaluate $\ln[\lambda_{\max}(h; k_*)/\lambda_{\max}(0; k_*)]$ directly over $0 < h \le 2\sqrt{n}/T_*$. To trace the first-order coexistence curve at fixed $k < k_*$, setting $\tilde{f}(Th) = \tilde{f}(0)$ solves directly for the temperature at which field $h$ ties with the paramagnet,
\begin{equation}
  T = \frac{2}{h^2}\ln\frac{\lambda_{\max}(h; k)}{\lambda_{\max}(0; k)},
\end{equation}
and maximizing this quantity over $h > 0$ gives the equilibrium coexistence temperature $T$ and magnetization jump $\Delta m = Th$.

\section{Large-$n$ Expansion of the Quartic Landau Coefficient}
\label{app:large_n_a4}

To expand~\eqref{eq:a4_recall} in powers of $1/n$ along the antiferromagnetic instability line [$u = (T - 1)/(T + 1)$ for $T \in (0, 1)$], we eliminate $v$ using 
the Bessel ratio $u(k) = \operatorname{sgn}(k)\,I_{n/2}(|k|)/I_{n/2 - 1}(|k|)$ introduced in Section~\ref{sec:first_order}. Differentiating $u(k)$ via the standard Bessel derivative identities $I_\nu'(s) = I_{\nu - 1}(s) - (\nu/s)I_\nu(s)$ and $I_{\nu - 1}'(s) = I_\nu(s) + [(\nu - 1)/s]I_{\nu - 1}(s)$ ($\nu = n/2$) gives the Riccati equation
\begin{equation}
  \frac{\mathrm{d}u}{\mathrm{d}k} = 1 - u^2 - \frac{n - 1}{k}\,u.
  \label{eq:app_du_dk}
\end{equation}
Since $1 - v = nu/k$ from Section~\ref{sec:first_order}, the last term equals $(1 - 1/n)(1 - v)$, so~\eqref{eq:app_du_dk} yields an exact relation for $1 - v$:
\begin{equation}
  \frac{1}{1 - v} = \frac{1 - 1/n}{1 - u^2}\,\frac{1}{1 - u'(k)/(1 - u^2)}.
  \label{eq:app_riccati_v}
\end{equation}

At leading order in $1/n$, Eq.~\eqref{eq:app_riccati_v} gives $nu/k = 1 - v = 1 - u^2 + O(1/n)$, i.e., $k = nu/(1 - u^2) + O(1)$. Differentiating with respect to $u$ yields $\mathrm{d}k/\mathrm{d}u = n(1 + u^2)/(1 - u^2)^2 + O(1)$, and hence
\begin{equation}
  \frac{u'(k)}{1 - u^2}
  = \frac{1}{n}\,\frac{1 - u^2}{1 + u^2} + O(n^{-2})
  = \frac{1}{n}\,\frac{2T}{1 + T^2} + O(n^{-2}),
  \label{eq:app_uprime}
\end{equation}
where we used $u = (T - 1)/(T + 1)$, for which $1 - u^2 = 4T/(1 + T)^2$ and $1 + u^2 = 2(1 + T^2)/(1 + T)^2$. Substituting~\eqref{eq:app_uprime} into~\eqref{eq:app_riccati_v}
and expanding to first order in $1/n$, we obtain
\begin{align}
  3T\,\frac{1 + v}{1 - v} - 2
  &= \frac{3T^2 - 1}{2}
  - \frac{3}{2n}\frac{(1 - T^2)^2}{1 + T^2}
  + O(n^{-2}).
  \label{eq:app_bracket}
\end{align}
Finally, substituting~\eqref{eq:app_bracket} and $\frac{2(n - 1)}{n + 2} = 2 - \frac{6}{n} + O(n^{-2})$ into~\eqref{eq:a4_recall}, the $O(1)$ terms cancel identically, $(3T^2 - 1) - 2\cdot\frac{3T^2 - 1}{2} = 0$, leaving
\begin{align}
  T^2 a_4
  &= \frac{3}{n}\left[(3T^2 - 1) + \frac{(1 - T^2)^2}{1 + T^2}\right] + O(n^{-2}) \nonumber \\
  &= \frac{3}{n}\,\frac{(3T^4 + 2T^2 - 1) + (T^4 - 2T^2 + 1)}{1 + T^2} + O(n^{-2})
   = \frac{12T^4}{n(1 + T^2)} + O(n^{-2}).
  \label{eq:app_a4_large_n}
\end{align}

\bibliography{bibliography}

\end{document}